\documentclass[11pt]{article}
\usepackage[margin=1in]{geometry}
\usepackage{amsmath,amssymb,amsthm,mathtools}
\usepackage{booktabs}
\usepackage{enumitem}
\usepackage[ruled,vlined,linesnumbered]{algorithm2e}
\usepackage{xcolor}
\usepackage[colorlinks=true,linkcolor=blue!60!black,citecolor=blue!60!black,urlcolor=blue!60!black]{hyperref}
\usepackage[capitalise,nameinlink]{cleveref}

\newtheorem{theorem}{Theorem}[section]
\newtheorem{lemma}[theorem]{Lemma}
\newtheorem{corollary}[theorem]{Corollary}

\theoremstyle{definition}
\newtheorem{definition}[theorem]{Definition}
\theoremstyle{remark}
\newtheorem{remark}[theorem]{Remark}

\crefname{algocf}{Algorithm}{Algorithms}

\newcommand{\cF}{\mathcal{F}}
\newcommand{\cG}{\mathcal{G}}
\newcommand{\cH}{\mathcal{H}}
\newcommand{\cB}{\mathcal{B}}
\newcommand{\R}{\mathbb{R}}
\newcommand{\E}{\mathbb{E}}
\newcommand{\OPT}{\mathrm{OPT}}

\newcommand{\bx}[2]{[#1,#2]}
\DeclareMathOperator{\supp}{supp}
\DeclareMathOperator{\interior}{int}
\DeclareMathOperator{\polylog}{polylog}

\title{Constant-factor approximation algorithms for \\piercing axis-parallel rectangles}
\author{Sathish Govindarajan\thanks{
Indian Institute of Science, Bengaluru, India} 
\and T. M. Sreesankar \thanks{
Indian Institute of Science, Bengaluru, India}}
\date{}

\begin{document}
\maketitle

\begin{abstract}
Given $n$ axis-parallel rectangles in the plane, the minimum piercing problem asks for the fewest points meeting all of them. The best approximation ratio known so far was $O(\log\log \OPT)$, obtained by rounding the natural LP with $\varepsilon$-nets. 

Zerbib recently announced that every family of axis parallel rectangles satisfies $\tau^*\le A\,\nu$ with $A=29{,}491{,}200$, where $\tau^*$ is the fractional piercing number and $\nu$ the packing number. Based on this, we give the first constant factor approximation algorithm for the minimum piercing problem. More specifically, we give:
\begin{enumerate}[label=(\roman*),nosep]
\item a Las Vegas algorithm, running in expected polynomial time, whose output is \emph{always} a piercing set of size less than $657\cdot\OPT$;
\item a deterministic polynomial-time algorithm whose output has size less than $2{,}180\cdot\OPT$.
\end{enumerate}

\end{abstract}

\section{Introduction}

The minimum piercing problem is a fundamental geometric
optimization problem with applications in facility location,
sensor networks, resource allocation, and geometric covering.
Given a family $\cF$ of $n$ axis-parallel rectangles in the
plane, the objective is to compute a minimum-cardinality
set of points $P \subseteq \mathbb{R}^2$ such that every
rectangle in $\cF$ contains at least one point of $P$.
The minimum cardinality of such a set is called the
\emph{piercing number}, denoted by $\tau(\cF)$.
A closely related quantity is the \emph{packing number},
denoted by $\nu(\cF)$, which is the maximum cardinality
of a pairwise disjoint subfamily of $\cF$.
Clearly,
\[
    \nu(\cF) \leq \tau(\cF).
\]
Although these two quantities coincide for intervals on
the real line, they can differ for axis-parallel rectangles
in the plane. Moreover, unlike the one-dimensional case,
computing a minimum piercing set for rectangles is NP-hard~\cite{FPT81}.

\paragraph{Approximation algorithms.}

Early approximation algorithms for piercing axis-parallel
rectangles were based on recursive geometric partitioning
and the relationship between packing and piercing numbers.
A standard divide-and-conquer approach partitions the input
rectangles using a vertical line, computes an optimal
piercing set for the rectangles intersecting the line,
and recursively processes the remaining rectangles.
Such approaches yield logarithmic approximation guarantees.

More generally, the problem can be formulated as a geometric
hitting set problem by restricting the candidate piercing
points to a polynomial-sized grid induced by the boundaries
of the input rectangles. The bounded VC-dimension of the
resulting range space, together with the framework of
Br\"onnimann and Goodrich~\cite{BG}, yields an
$O(\log \OPT)$-approximation, where $\OPT=\tau(\cF)$.

A significant improvement was obtained through the
construction of small $\varepsilon$-nets for axis-parallel
rectangles. Aronov, Ezra, and Sharir~\cite{AES}
established the existence of $\varepsilon$-nets of size
\[
    O\left(
        \frac{1}{\varepsilon}
        \log\log\frac{1}{\varepsilon}
    \right).
\]
Combined with standard reweighting or LP-rounding
techniques~\cite{BG,ERS}, this result yields an
$O(\log\log\OPT)$-approximation for the minimum
piercing problem.

Subsequently, Pach and Tardos~\cite{PT} established
a matching asymptotic lower bound on the size of strong
$\varepsilon$-nets for axis-parallel rectangles.
This lower bound demonstrates a fundamental limitation
of approximation techniques based solely on general
strong $\varepsilon$-net bounds. However, it does not
rule out constant-factor approximation algorithms for
the continuous piercing problem, where the piercing
points can be chosen anywhere in the plane.

\paragraph{Special classes of rectangles.}

Stronger approximation guarantees are known when the
input rectangles satisfy additional geometric restrictions.
For instance, Chan and Al Mahmood~\cite{CM05}
developed a polynomial-time approximation scheme (PTAS)
for piercing axis-parallel unit-height rectangles.

Polynomial-time approximation schemes are also known for
piercing families of squares and, more generally, suitable
families of pseudodisks through local-search
techniques~\cite{MR10}.
Constant-factor bounds relating packing and piercing
numbers were previously established for rectangles of
bounded aspect ratio by Chudnovsky, Spirkl, and
Zerbib~\cite{CSZ18}.

\paragraph{Recent advances in efficient approximation
algorithms.}

While much of the earlier work focused on improving
approximation ratios, recent research has also addressed
the computational efficiency of constructing piercing
sets. Agarwal, Har-Peled, Raychaudhury, and
Sintos~\cite{AHRS24} developed a randomized
$O(\log\log\OPT)$-approximation algorithm for piercing
axis-parallel boxes in any fixed dimension $d$, with
an expected running time of $O(n^{d/2}\polylog n)$.
Their approach combines multiplicative weight updates,
weak $\varepsilon$-nets, and geometric data structures.
For rectangles in the plane, they further obtained an
expected running time of $O(n\log\OPT)$ when $\OPT$
is sufficiently small relative to $n$.

More recently, Bhore and Chan~\cite{BC25} developed a
general framework for efficient static and dynamic
geometric approximation algorithms. For piercing
axis-parallel boxes in any fixed dimension, they obtained
an $O(\log\log n)$-approximation algorithm with running
time $O(n^{1+\delta})$, for any fixed constant $\delta>0$. 
These results substantially improve the
computational efficiency of approximation algorithms,
particularly in higher dimensions.

\paragraph{Packing versus piercing.}

An important line of research in discrete geometry concerns
bounding the piercing number of a family of rectangles
in terms of its packing number. Gy\'arf\'as and
Lehel~\cite{GL85} posed the question of whether there
exists an absolute constant $C$ such that
\[
    \tau(\cF) \leq C\nu(\cF)
\]
for every finite family $\cF$ of axis-parallel rectangles.

Classical results established an upper bound of
$O(\nu\log\nu)$~\cite{Kar91}, and subsequent work of Correa et al.~\cite{CFPS} improved the bound to $\nu (\log \log \nu)^2$. This was further improved to $O(\nu\log\log\nu\log\log\log\nu)$ by Rao, Eom, and Kim~\cite{REK}. Most recently, Zerbib~\cite{Zer} announced a resolution
of the Gy\'arf\'as--Lehel problem by establishing the
linear bound
\[
    \tau(\cF) = O(\nu(\cF)).
\]

The heart of the argument of Zerbib is the following fractional statement.

\begin{theorem}[Zerbib~{\cite[Prop.~4 and Lemma 5]{Zer}}]\label{thm:zerbib}
There is an absolute constant $A=29{,}491{,}200$ such that $\tau^*(\cH)\le A\,\nu(\cH)$ for every finite family $\cH$ of rectangles. 
\end{theorem}

We present the first constant factor approximation algorithms for the piercing problem. 

\begin{theorem}[randomized]\label{thm:main-rand}
There is a Las Vegas algorithm that, given $n$ rectangles $\cF$, always outputs a piercing set $P$ with
\[ |P| \;\le\; 655.3\,\tau^*(\cF)+\lfloor\log_{32}\tau^*(\cF)\rfloor+1 \;<\; 657\cdot\OPT , \]
and solves at most $2\lfloor\log_{32}\tau^*(\cF)\rfloor+3$ linear programs in expectation.
\end{theorem}

The randomized algorithm resamples LP rounds until the fractional piercing number of the unpierced family contracts by a fixed factor, which an LP certifies. The analysis of the algorithm uses \cref{thm:zerbib}.

We next derandomize this algorithm to get the following:
\begin{theorem}[deterministic]\label{thm:main-det}
 There is a deterministic algorithm that, given $n$ rectangles $\cF$, outputs a piercing set $P$ with
\[ |P| \;\le\; 2178.3\,\tau^*(\cF)+\lfloor\log_{32}\tau^*(\cF)\rfloor+1 \;<\; 2180\cdot\OPT , \]
using $O(n^7\log n)$ arithmetic operations on rationals of polynomial bit length, plus $O(\log n)$ LP solves.
\end{theorem}

The deterministic algorithm applies the method of conditional expectations to a pessimistic estimator taken from the Rao--Eom--Kim/Zerbib sampling argument. The estimator is restricted to guillotine-separable configurations of disjoint boxes so that a dynamic program computes it. Two ingredients make the constants work: a box lemma with the sharp constant $1/12$, proved via Goodman's inequality on monochromatic triangles, and a fragment lemma. The fragment lemma uses linear-size binary space partitions (Berman, DasGupta and Muthukrishnan) to sidestep the $\Theta(n/\log^* n)$ barrier for guillotine separability.


\paragraph{Overview.} \Cref{sec:prelim} collects the tools: candidate points, the box lemma (\cref{lem:box}), the pairing lemma (\cref{lem:pairing}), and the sampling lemma (\cref{lem:sampling}), which generalizes Zerbib's Lemma~11. \Cref{sec:rand} gives the randomized algorithm. Its key feature is that a round is accepted only when $\tau^*$ of the unpierced family drops by a factor $q$, and an LP verifies this. Because $\tau^*$ shrinks geometrically from $\tau^*(\cF)\le\OPT$, the total cost is $O(\log A)\cdot\OPT$. \Cref{sec:det} derandomizes a round. The proof of \cref{lem:sampling} yields a pessimistic estimator, a weighted count of configurations of pairwise disjoint boxes. Counting all such configurations is intractable, so we count only guillotine-separable ones, by a dynamic program over grid regions. Gajjala, Raman and Ray~\cite{GRR} show that guillotine cuts keeping rectangles whole separate only a $\Theta(1/\log^*n)$ fraction of a packing, which would lose a factor $\log\log^*\OPT$. We avoid this because witnesses do not need whole rectangles: a linear-size BSP~\cite{BDM} cuts most rectangles into at most three pieces, and one heavy piece per rectangle suffices.

\section{Preliminaries}\label{sec:prelim}

For points $u,v\in\R^2$ let $\bx uv$ be the smallest closed rectangle containing both. For a finite measure $\mu$ on $\R^2$ and a set $S$ we write $\mu(S)$ for its mass. Throughout, $\cF$ is a finite family of $n$ rectangles.

\subsection{Candidate points and the LP}

For a rectangle $R=X\times Y$ write $\ell(R)=\min X$ and $b(R)=\min Y$. Let
\[ Q(\cF)=\{(\ell(R),b(R')) : R,R'\in\cF\}, \qquad |Q(\cF)|\le n^2 . \]

\begin{lemma}\label{lem:cand}
For every point $p$ there is $p'\in Q(\cF)$ that lies in every member of $\cF$ containing $p$. Hence there are optimal integral and fractional piercings supported on $Q(\cF)$.
\end{lemma}
\begin{proof}
Let $S=\{R\in\cF:p\in R\}\neq\emptyset$ and $p'=(\max_{R\in S}\ell(R),\max_{R\in S}b(R))$. Then $p'\in Q(\cF)$. For each $R\in S$, $\ell(R)\le p'_x\le p_x\le\max X_R$, and similarly in $y$, so $p'\in R$. If $S=\emptyset$, $p$ pierces nothing and may be discarded.
\end{proof}

Hence $\tau^*(\cF)$ is the optimum of the linear program
\begin{equation}\label{eq:lp}
\min\sum_{p\in Q(\cF)}w_p \quad\text{s.t.}\quad \sum_{p\in Q(\cF)\cap R}w_p\ge1\ \ (R\in\cF),\qquad w\ge0 ,
\end{equation}
which has $n$ constraints and at most $n^2$ variables. We always use a basic optimal solution, so its support $U$ has $|U|\le n$. For an optimal $w$ with value $r=\tau^*(\cF)\ge1$, the \emph{normalized LP measure} $\mu=w/r$ is a probability measure on $U$ with $\mu(R)\ge1/r$ for all $R\in\cF$.

\subsection{The box lemma}

\begin{lemma}[box lemma]\label{lem:box}
Let $\lambda$ be a finitely supported probability measure on $\R^2$, and let $U,V,W$ be independent with law $\lambda$. Then
\[\Pr\bigl[W\in\bx UV\bigr]\ \ge\ \tfrac1{12}.\]
Consequently, for every $0<\beta<\frac1{12}$,
\begin{equation}\label{eq:gamma}
\Pr\bigl[\lambda(\bx UV)\ge\beta\bigr]\ \ge\ \gamma(\beta):=\frac{1/12-\beta}{1-\beta}.
\end{equation}
In particular, $\beta=4/49$ gives $\gamma=1/540$.
\end{lemma}

\begin{proof}
\emph{Step 1: absolutely continuous laws.} Let $\nu$ be a probability measure with a density. Then the coordinates of independent samples are almost surely distinct. Colour a pair of points $p,p'$ \emph{increasing} if $(p_x-p'_x)(p_y-p'_y)>0$ and \emph{decreasing} otherwise. For three points with distinct coordinates, $W\in\bx UV$ holds exactly when $W$ is the middle point in both coordinates. This happens exactly when the three pairs all have the same colour and $W$ is the middle point of the triple. Given that the triple is monochromatic, each of the three points is the middle point with probability $1/3$, by exchangeability. Hence $\Pr[W\in\bx UV]=\frac13\Pr[\text{mono}]$.

Let $X_1,X_2,X_3$ be independent with law $\nu$, let $c_{ij}$ be the indicator that the pair $(X_i,X_j)$ is increasing, and let $d=\E c_{12}$. Expanding,
\[ \Pr[\text{mono}] = \E\bigl[c_{12}c_{13}c_{23}+(1-c_{12})(1-c_{13})(1-c_{23})\bigr] = 1-3d+3\,\E[c_{12}c_{13}] . \]
By Jensen's inequality, $\E[c_{12}c_{13}]=\E_{X_1}\bigl[(\E[c_{12}\mid X_1])^2\bigr]\ge d^2$. Therefore $\Pr[\text{mono}]\ge 1-3d+3d^2\ge\frac14$. This is Goodman's inequality~\cite{Goo}. So $\Pr[W\in\bx UV]\ge\frac1{12}$.

\emph{Step 2: atoms.} Write $\lambda=\sum_a p_a\delta_a$, and let $g>0$ be the smallest positive difference between two coordinates of atoms in the same axis ($g=1$ if there is none). For $0<\varepsilon<g$, let $\lambda_\varepsilon=\sum_a p_a\,\mathrm{Unif}(a+[0,\varepsilon]^2)$. Couple a sample $(U,V,W)$ from $\lambda$ with a sample $(U',V',W')$ from $\lambda_\varepsilon$ through the atoms. Suppose $W'_x$ lies between $U'_x$ and $V'_x$. If $W_x<\min(U_x,V_x)$, then $W_x\le\min(U_x,V_x)-g$, so $W'_x<W_x+g\le\min(U'_x,V'_x)$, a contradiction. The same holds on the other side and in $y$. Hence $W'\in\bx{U'}{V'}$ implies $W\in\bx UV$, and Step~1 applied to $\lambda_\varepsilon$ gives the claim.

\emph{Consequence.} Let $Z=\lambda(\bx UV)\in[0,1]$. Then $\E Z=\Pr[W\in\bx UV]\ge\frac1{12}$, and $\E Z\le\beta+(1-\beta)\Pr[Z\ge\beta]$, which gives \eqref{eq:gamma}. For $\beta=4/49$, $\gamma=\frac{1/12-4/49}{45/49}=\frac{1}{588}\cdot\frac{49}{45}=\frac1{540}$.
\end{proof}

\begin{remark}
The constant $\frac1{12}$ is sharp. Take $\nu$ uniform on two increasing segments placed in decreasing position: a quarter of all triples are monotone. Zerbib's argument~\cite[(15)]{Zer}, via Erd\H{o}s--Szekeres on five points, gives $\frac1{30}$ in place of $\frac1{12}$.
\end{remark}

\subsection{The pairing lemma}

The following counting statement and its proof are due to Zerbib~\cite[proof of Lemma~11]{Zer}; we include a proof for completeness.

\begin{lemma}[pairing lemma]\label{lem:pairing}
Any $2k$ labelled points in the plane (coincidences allowed) admit at most $3^{2k}$ perfect matchings into $k$ pairs whose boxes are pairwise disjoint.
\end{lemma}
\begin{proof}
Order the points by $x$-coordinate, breaking ties by label. In each pair, call the earlier point the \emph{start} and the later one the \emph{end}. Label each point with one of three symbols: \emph{start}; \emph{end whose start has $y$-coordinate $\le$ its own}; \emph{end whose start has larger $y$-coordinate}. We claim that the symbol string determines the matching.

Scan the points in order. When we reach an end $e$ with start $a$, suppose some other start $b$, still unmatched at this moment, has $y_b$ in the closed interval between $y_a$ and $y_e$. Then $b$ precedes $e$ and the end of $b$ follows $e$, so $x_b\le x_e\le x_{\mathrm{end}(b)}$. Hence the point $(x_e,y_b)$ lies in both $\bx ae$ and $\bx b{\mathrm{end}(b)}$, a contradiction. So $a$ is the unique unmatched start whose $y$-coordinate lies on the side of $y_e$ indicated by the symbol and is closest to $y_e$. Thus the matching is recovered pair by pair.
\end{proof}

\begin{corollary}\label{cor:count}
Let $\mu$ be a finitely supported probability measure, and give each \emph{ordered} pair $(u,v)$ of support points the box $\bx uv$ and the weight $\mu(u)\mu(v)$. Then for every $k\ge1$,
\[ C_k:=\sum_{\substack{\{(u_1,v_1),\dots,(u_k,v_k)\}\\ \text{boxes pairwise disjoint}}}\ \prod_{j=1}^k\mu(u_j)\mu(v_j)\ \le\ \frac{18^k}{(2k)!}. \]
\end{corollary}
\begin{proof}
Let $X_1,\dots,X_{2k}$ be independent with law $\mu$. Disjoint boxes are distinct, so each $k$-set in the sum corresponds to exactly $k!$ ordered tuples. Hence\[ k!\,C_k=\Pr\bigl[\bx{X_1}{X_2},\dots,\bx{X_{2k-1}}{X_{2k}}\text{ are pairwise disjoint}\bigr].\] By exchangeability we may first apply an independent uniform permutation to the $2k$ samples. For fixed samples, a permutation produces disjoint consecutive boxes only if the matching it induces has pairwise disjoint boxes. By \cref{lem:pairing} there are at most $3^{2k}$ such matchings, and each is induced by $2^kk!$ permutations. So the probability is at most $3^{2k}2^kk!/(2k)!$.
\end{proof}

\subsection{The sampling lemma}

\begin{lemma}[sampling lemma; cf.~{\cite[Lemma 11]{Zer}}]\label{lem:sampling}
Let $\cG$ be a finite family of rectangles and $\mu$ a finitely supported probability measure with $\mu(R)\ge1/r$ for all $R\in\cG$. Let $0<\beta<\frac1{12}$ and $\gamma=\gamma(\beta)$. Draw $m$ independent points with law $\mu$. For every integer $s\ge1$, the probability that the members of $\cG$ missed by the sample contain $s$ pairwise disjoint members is at most
\[ \Bigl[\frac{18e^2r^2}{4\gamma s^2}\,e^{-m\beta/r}\Bigr]^s . \]
\end{lemma}
\begin{proof}
Let $P$ be the sample and $\mathsf E$ the event in question. Independently of $P$, draw $2s$ auxiliary points with law $\mu$ and group them into consecutive pairs with boxes $B_1,\dots,B_s$. Let $\mathcal Q(P)$ be the conditional probability, given $P$, that the $B_j$ are pairwise disjoint, each has $\mu(B_j)\ge\beta/r$, and none meets $P$.

\emph{Lower bound on $\mathsf E$.} Fix pairwise disjoint missed members $R_1,\dots,R_s$ and a bijection $\sigma$ from pairs to these rectangles. Consider the event that both points of pair $j$ lie in $R_{\sigma(j)}$ and $\mu(B_j)\ge\beta\mu(R_{\sigma(j)})$. Its probability is at least $\prod_j\gamma\mu(R_{\sigma(j)})^2\ge(\gamma/r^2)^s$: apply \cref{lem:box} to $\mu(\cdot\mid R)$ and note $B_j\subseteq R_{\sigma(j)}$. These events are disjoint for distinct $\sigma$, and each implies the event defining $\mathcal Q(P)$, because boxes inside disjoint missed rectangles are disjoint and avoid $P$. So $\mathcal Q(P)\ge s!\,(\gamma/r^2)^s$ on $\mathsf E$.

\emph{Upper bound.} Given the auxiliary points, if the boxes are pairwise disjoint and each has mass at least $\beta/r$, then $P$ avoids their union with probability $(1-\sum_j\mu(B_j))^m\le e^{-ms\beta/r}$. Combined with \cref{cor:count}, $\E\,\mathcal Q(P)\le\frac{18^s s!}{(2s)!}e^{-ms\beta/r}$.

By Markov's inequality, $\Pr[\mathsf E]\le\E\mathcal Q/(s!(\gamma/r^2)^s)\le(18r^2/\gamma)^s e^{-ms\beta/r}/(2s)!$. The bound follows from $(2s)!\ge(2s/e)^{2s}$.
\end{proof}

\section{The randomized algorithm}\label{sec:rand}

Fix $\beta\in(0,\frac1{12})$, $\gamma=\gamma(\beta)$, an integer $q\ge2$, and
\begin{equation}\label{eq:LR}
\Lambda_R=\ln\frac{9e^2A^2q^2}{\gamma}.
\end{equation}

\begin{algorithm}[h]
\caption{\textsc{Iterated LP sampling} (Las Vegas)}\label{alg:rand}
$P\leftarrow\emptyset$;\ $\cG\leftarrow\cF$\;
\While{$\cG\neq\emptyset$}{
  solve \eqref{eq:lp} for $\cG$; let $r=\tau^*(\cG)$ and $\mu$ the normalized LP measure\;
  \Repeat{$r'<r/q$}{
    $S\leftarrow$ $\lceil r\Lambda_R/\beta\rceil$ independent points with law $\mu$\;
    $\cG'\leftarrow\{R\in\cG: R\cap S=\emptyset\}$;\ $r'\leftarrow\tau^*(\cG')$ \tcp*{$r'=0$ if $\cG'=\emptyset$}
  }
  $P\leftarrow P\cup S$;\ $\cG\leftarrow\cG'$\;
}
\Return $P$\;
\end{algorithm}

\begin{lemma}\label{lem:round-rand}
In each round, every attempt satisfies $r'<r/q$ with probability at least $\frac12$.
\end{lemma}
\begin{proof}
Let $s=\lceil r/(Aq)\rceil\ge1$. Since $m\beta/r\ge\Lambda_R$, \cref{lem:sampling} bounds the bracket by
\[ \frac{18e^2r^2}{4\gamma s^2}\cdot\frac{\gamma}{9e^2A^2q^2}=\frac{r^2}{2s^2A^2q^2}\le\frac12 . \]
So with probability at least $1-2^{-s}\ge\frac12$, the missed family $\cG'$ has $\nu(\cG')\le s-1<r/(Aq)$. Then \cref{thm:zerbib} gives $\tau^*(\cG')\le A\nu(\cG')<r/q$.
\end{proof}

\begin{theorem}\label{thm:rand}
\Cref{alg:rand} always returns a piercing set $P$ of $\cF$ with
\[ |P|\le\frac{\Lambda_R}{\beta}\cdot\frac{q}{q-1}\,\tau^*(\cF)+\lfloor\log_q\tau^*(\cF)\rfloor+1 . \]
and the expected number of LP solves is at most $2\lfloor\log_q\tau^*(\cF)\rfloor+3$.
\end{theorem}
\begin{proof}
Let $r_0=\tau^*(\cF)$ and let $r_i$ be the value at the start of round $i$. The acceptance test forces $r_{i+1}<r_i/q$, so $r_i<r_0q^{-i}$. A nonempty family has $\tau^*\ge1$, so there are at most $\lfloor\log_qr_0\rfloor+1$ rounds. Round $i$ adds at most $r_i\Lambda_R/\beta+1$ points, and summing the geometric series gives the bound. The loop ends only when $\cG=\emptyset$, so $P$ pierces $\cF$. The bound on LP solves follows from \cref{lem:round-rand}: there is one initial solve, and each round uses a geometric number of attempts with mean at most $2$, each attempt solving one LP whose solution is reused in the next round.
\end{proof}

\begin{proof}[Proof of \cref{thm:main-rand}]
Take $\beta=4/49$, so $\gamma=1/540$, and $q=32$. Then $\frac{\Lambda_R}{\beta}\cdot\frac{q}{q-1}=\frac{49}{4}\ln(9e^2A^2\cdot1024\cdot540)\cdot\frac{32}{31}\le655.3$ for $A=29{,}491{,}200$. Finally $\tau^*\le\OPT$, and $\lfloor\log_q x\rfloor+1\le x$ for $x\ge1$.
\end{proof}


\paragraph{Running time.}
The piercing LP~\eqref{eq:lp} has at most $n$ constraints and $n^2$ variables. The LP optimal solution can be computed in
polynomial time (e.g.\ by the ellipsoid method). Since
$r\le|\mathcal G|\le n$, an attempt draws $\lceil r\Lambda_R/\beta\rceil=O(n)$
points from $\mu$, each using $O(n\log n)$ random bits in expectation,
and then tests every rectangle against the at most $|U|\le n$ distinct
sampled points, in $O(n^2)$ operations. By Theorem~\ref{thm:rand}, the
expected number of attempts, and hence of LP solves, is at most
$2\lfloor\log_q\tau^*(\mathcal F)\rfloor+3=O(\log n)$. So
Algorithm~\ref{alg:rand} runs in expected polynomial time.

\section{The deterministic algorithm}\label{sec:det}

Fix a round: $\cG$, $r=\tau^*(\cG)$, and the normalized LP measure $\mu$ with support $U$, $|U|\le n$. Let $X_1<\dots<X_N$ and $Y_1<\dots<Y_M$ be the distinct coordinates of points of $U$, so $N,M\le n$. Fix parameters $\theta>0$, $\beta\in(0,\frac1{12})$, $\gamma=\gamma(\beta)$, an integer $q\ge2$, and set
\begin{equation}\label{eq:LD}
\Lambda_D=2\ln\frac{108\sqrt \theta\,A\,q}{\sqrt\gamma\,\ln(1+\theta)},\qquad m=\Bigl\lceil\frac{3r\Lambda_D}{\beta}\Bigr\rceil,\qquad \lambda=\frac{9\theta\,r^2}{\gamma}.
\end{equation}

\subsection{Boxes, separability and the estimator}

A \emph{box} is an ordered pair $(u,v)\in U^2$, identified with $\bx uv$. In index form it is $[a,b]\times[c,d]$, with $X_a,X_b$ the $x$-coordinates of $u,v$ in increasing order and $Y_c,Y_d$ likewise; $\mathrm{lc}(B)=a$ and $\mathrm{rc}(B)=b$ denote its left and right columns. A box is \emph{heavy} if $\mu(\bx uv)\ge\beta/(3r)$.

\begin{definition}
A finite set $S$ of boxes is \emph{guillotine separable} if $|S|\le1$, or if some horizontal or vertical line meets no box of $S$, has boxes of $S$ on both sides, and each side is guillotine separable. Separable sets consist of pairwise disjoint boxes.
\end{definition}

\begin{definition}[derivations]
A \emph{derivation} of a set $S$ of boxes is defined recursively. If $|S|=1$, the only derivation is the leaf. Otherwise a derivation is a triple $((\mathsf V,c),D_1,D_2)$ such that, with $S_1=\{B\in S:\mathrm{rc}(B)\le c\}$ and $S_2=\{B\in S:\mathrm{lc}(B)\ge c+1\}$, we have $S=S_1\sqcup S_2$, both parts are nonempty, $c=\max_{B\in S_1}\mathrm{rc}(B)$ (the cut is \emph{tight}), and $D_i$ is a derivation of $S_i$. Triples $((\mathsf H,c),D_1,D_2)$ are defined in the same way with rows.
\end{definition}

\begin{lemma}\label{lem:deriv}
Every guillotine-separable set $S$ of $k\ge1$ boxes has at least one and at most $8^{k-1}$ derivations. A set with a derivation is guillotine separable.
\end{lemma}
\begin{proof}
Suppose a vertical line $x=\xi$ separates $S$. Let $S_1$ be the boxes to its left and $c=\max_{S_1}\mathrm{rc}$. Then $X_c<\xi<X_{\mathrm{lc}(B)}$ for each $B$ to the right of the line, so $\mathrm{lc}(B)\ge c+1$ and $(\mathsf V,c)$ is a valid tight cut. Existence follows by induction. Conversely, a tight cut is realized by the line $x=(X_c+X_{c+1})/2$.

For the upper bound, fix a direction and $j\in\{1,\dots,k-1\}$. Two valid cuts $c<c'$ in that direction with $|S_1|=j$ satisfy $S_1(c)\subseteq S_1(c')$, hence $S_1(c)=S_1(c')$ and, by tightness, $c=c'$. Let $D(k)$ be the maximum number of derivations of a set of $k$ boxes. A derivation of $S$
is determined by its root cut and by derivations of $S_1$ and $S_2$. For each of the
$2$ directions and each $j=|S_1|$ there is at most one root cut, so $D(1)=1$ and
$D(k)\le 2\sum_{j=1}^{k-1}D(j)D(k-j)$. Hence $D(k)\le2^{k-1}\mathrm{Cat}_{k-1}\le8^{k-1}$, where $\mathrm{Cat}_m=\frac{1}{m+1}\binom{2m}{m}$ is the $m$-th Catalan number.
\end{proof}

When $t$ of the $m$ points have been chosen, forming the set $P_t$, each heavy box $B=(u,v)$ receives the weight
\[ w_t(B)=\mu(u)\mu(v)\cdot\mathbf 1[\bx uv\cap P_t=\emptyset]\cdot\bigl(1-\mu(\bx uv)\bigr)^{m-t}. \]
The \emph{estimator} is
\begin{equation}\label{eq:phi}
\Phi_t(P_t)=\sum_{(S,D)}\lambda^{|S|}\prod_{B\in S}w_t(B),
\end{equation}
where the sum ranges over finite sets $S$ of heavy boxes together with a derivation $D$ of $S$. The empty set contributes $1$.

\subsection{Computing the estimator}

\begin{lemma}\label{lem:dp}
$\Phi_t(P_t)$ can be computed with $O(n^5)$ arithmetic operations.
\end{lemma}
\begin{proof}
For index ranges $R=[x_1,x_2]\times[y_1,y_2]$, let $F(R)$ be the sum in \eqref{eq:phi} restricted to nonempty $S$ whose boxes lie in $R$; set $F=0$ on empty ranges. Classifying $(S,D)$ by its root gives
\begin{align*}
F(R)={}&\sum_{B\subseteq R}\lambda w_t(B)
+\sum_{c=x_1}^{x_2-1}\bigl[F([x_1,c]\times[y_1,y_2])-F([x_1,c-1]\times[y_1,y_2])\bigr]\,F([c+1,x_2]\times[y_1,y_2])\\
&+\sum_{c=y_1}^{y_2-1}\bigl[F([x_1,x_2]\times[y_1,c])-F([x_1,x_2]\times[y_1,c-1])\bigr]\,F([x_1,x_2]\times[c+1,y_2]).
\end{align*}
The bracket counts exactly the pairs supported in $[x_1,c]$ that use column $c$, which are the tight left parts. Then $\Phi_t=1+F([1,N]\times[1,M])$. There are $O(n^4)$ index ranges and $O(n)$ cuts per range. The first sum is a four-dimensional dominance sum over the at most $n^2$ boxes, which prefix sums give for all ranges in $O(n^4)$ time.
\end{proof}

\subsection{Three properties of the estimator}

\begin{lemma}[supermartingale]\label{lem:supermart}
For every $t<m$ and every $P_t$, $\sum_{p\in U}\mu(p)\,\Phi_{t+1}(P_t\cup\{p\})\le\Phi_t(P_t)$. Hence some $p\in U$ satisfies $\Phi_{t+1}(P_t\cup\{p\})\le\Phi_t(P_t)$.
\end{lemma}
\begin{proof}
It suffices to check this for a single term $(S,D)$. The boxes of $S$ are pairwise disjoint, so $\sum_p\mu(p)\mathbf 1[p\notin\bigcup S]=1-\sum_{B\in S}\mu(B)\le\prod_{B\in S}(1-\mu(B))$. Multiplying by $\prod_B(1-\mu(B))^{m-t-1}$ gives the claim.
\end{proof}

\begin{lemma}[start]\label{lem:start}
$\Phi_0<\exp\bigl(12\sqrt\lambda\,e^{-\Lambda_D/2}\bigr)$.
\end{lemma}
\begin{proof}
A heavy box has $(1-\mu(B))^m\le e^{-m\beta/(3r)}\le e^{-\Lambda_D}$. By \cref{lem:deriv,cor:count},
\[ \Phi_0\le\sum_{k\ge0}\bigl(8\lambda e^{-\Lambda_D}\bigr)^kC_k\le\sum_{k\ge0}\frac{(144\lambda e^{-\Lambda_D})^k}{(2k)!}=\cosh\bigl(12\sqrt{\lambda e^{-\Lambda_D}}\bigr)<e^{12\sqrt\lambda e^{-\Lambda_D/2}} . \qedhere \]
\end{proof}

The third property needs a classical theorem on binary space partitions (BSPs). A BSP of a rectangle $T$ recursively splits $T$ by horizontal or vertical cuts, each spanning its current region.

\begin{theorem}[Berman, DasGupta, Muthukrishnan~{\cite[Thm.~2.1]{BDM}}]\label{thm:bdm}
Let $s$ pairwise disjoint rectangles lie in a rectangle $T$. Then $T$ has a BSP with at most $3s-1$ regions, each of whose interiors meets the interior of at most one of the rectangles.
\end{theorem}

\begin{lemma}[fragment lemma]\label{lem:fragment}
Let $R_1,\dots,R_s$ be pairwise disjoint rectangles with $\mu(R_i)\ge1/r$. Then there are a set $I$ of at least $\lceil(s+1)/3\rceil$ indices and, for each $i\in I$, a set $X_i\subseteq U\cap R_i$ and a region $T_i$ of a single BSP such that:
\begin{enumerate}[label=(\alph*),nosep]
\item $X_i\subseteq\interior T_i$, and the regions $T_i$ ($i\in I$) are distinct;
\item $\mu(X_i)\ge1/(3r)$;
\item no cut line of the BSP contains a point of $U$.
\end{enumerate}
\end{lemma}
\begin{proof}
Enlarge each $R_i$ slightly to a rectangle $R_i^+$ with $U\cap R_i^+=U\cap R_i$ and $U\cap R_i\subseteq\interior R_i^+$, such that the $R_i^+$ stay pairwise disjoint and no edge coordinate of any $R_i^+$ equals a coordinate of a point of $U$. This is possible because $U$ is finite and disjoint compact sets are at positive distance.

Apply \cref{thm:bdm} to the $R_i^+$ inside a rectangle $T$ whose interior contains all of them.
In each axis, the combinatorial structure of the BSP and which regions meet which
$\operatorname{int} R_i^+$ depend only on the relative order of the cut coordinates and the
edge coordinates of the $R_i^+$. In each open gap between consecutive edge coordinates, the
cut coordinates form a finite ordered set; replace them by new values in the same gap, in the
same order and with the same ties, avoiding the finitely many coordinates of points of $U$.
This preserves all these relative orders, so we obtain a BSP with the same properties.
Cuts lying on edge coordinates already avoid $U$, which gives (c).

Let $f_i\ge1$ be the number of regions whose interior meets $\interior R_i^+$. Each region meets at most one rectangle, so $\sum_if_i\le3s-1$. Let $I=\{i:f_i\le3\}$. Then $|I|+4(s-|I|)\le3s-1$, so $|I|\ge(s+1)/3$.

For $i\in I$, every point of $U\cap R_i$ lies in $\interior R_i^+$ and on no cut, hence in the interior of exactly one region. That region meets $\interior R_i^+$, so the points of $U\cap R_i$ fall into at most $3$ classes. Let $X_i$ be the heaviest class and $T_i$ its region. Then $\mu(X_i)\ge\mu(R_i)/3\ge1/(3r)$, and the $T_i$ are distinct because each region meets at most one $R_j^+$.
\end{proof}

\begin{lemma}[end]\label{lem:end}
If $P_m$ misses $s$ pairwise disjoint members of $\cG$, then $\Phi_m(P_m)\ge(1+\theta)^{(s+1)/3}$.
\end{lemma}
\begin{proof}
Apply \cref{lem:fragment} to the missed rectangles. For $i\in I$, let $\cB_i$ be the set of ordered pairs $(u',v')\in X_i^2$ with $\mu(\bx{u'}{v'})\ge\beta\mu(X_i)$.

Each such box lies in $R_i$, since rectangles are convex, so it avoids $P_m$. It is heavy, since $\beta\mu(X_i)\ge\beta/(3r)$. It lies in $\interior T_i$, since the interior of a rectangle is convex. Apply \cref{lem:box} to $\mu(\cdot\mid X_i)$, noting that $\mu(\bx{u'}{v'})\ge\mu(X_i)\cdot\mu(\bx{u'}{v'}\mid X_i)$. This gives $W_i:=\sum_{(u',v')\in\cB_i}\mu(u')\mu(v')\ge\gamma\mu(X_i)^2\ge\gamma/(9r^2)$, so $\lambda W_i\ge \theta$.

Choose a subset $J\subseteq I$ and one box from each $\cB_i$, $i\in J$. These boxes lie in the interiors of distinct BSP regions, which the cut lines never meet, so the BSP separates them. By \cref{lem:deriv}, each such choice is a set $S$ with at least one derivation, and distinct choices give distinct sets. Since $w_m(B)=\mu(u')\mu(v')$ for these boxes,
\[ \Phi_m\ge\prod_{i\in I}(1+\lambda W_i)\ge(1+\theta)^{|I|}\ge(1+\theta)^{(s+1)/3}. \qedhere \]
\end{proof}

\subsection{The algorithm and its analysis}

\begin{algorithm}[h]
\caption{\textsc{Deterministic piercing}}\label{alg:det}
$P\leftarrow\emptyset$;\ $\cG\leftarrow\cF$\;
\While{$\cG\neq\emptyset$}{
  solve \eqref{eq:lp} for $\cG$ (basic solution); let $r=\tau^*(\cG)$, $\mu$ the normalized LP measure, $U=\supp\mu$\;
  set $\Lambda_D,m,\lambda$ as in \eqref{eq:LD};\ $S\leftarrow\emptyset$\;
  \For{$t=1,\dots,m$}{
    $p\leftarrow\arg\min_{p'\in U}\Phi_t(S\cup\{p'\})$ \tcp*{\cref{lem:dp}}
    $S\leftarrow S\cup\{p\}$\;
  }
  $P\leftarrow P\cup S$;\ $\cG\leftarrow\{R\in\cG:R\cap S=\emptyset\}$\;
}
\Return $P$\;
\end{algorithm}

\begin{lemma}\label{lem:round-det}
Each round of \cref{alg:det} ends with $\tau^*(\cG_{\mathrm{new}})<r/q$.
\end{lemma}
\begin{proof}
By \cref{lem:supermart}, $\Phi_m(S)\le\Phi_0$. Substituting \eqref{eq:LD} into \cref{lem:start} gives
\[ 12\sqrt\lambda\,e^{-\Lambda_D/2}=36r\sqrt{\theta/\gamma}\cdot\frac{\sqrt\gamma\ln(1+\theta)}{108\sqrt\theta\,Aq}=\frac{r\ln(1+\theta)}{3Aq}, \]
so $\Phi_0<(1+\theta)^{r/(3Aq)}$. Let $s=\lceil r/(Aq)\rceil$. If $S$ missed $s$ pairwise disjoint members of $\cG$, \cref{lem:end} would give $\Phi_m\ge(1+\theta)^{(s+1)/3}>(1+\theta)^{r/(3Aq)}$, a contradiction. Hence $\nu(\cG_{\mathrm{new}})\le s-1<r/(Aq)$, and \cref{thm:zerbib} gives $\tau^*(\cG_{\mathrm{new}})<r/q$.
\end{proof}

\begin{theorem}\label{thm:det}
\Cref{alg:det} returns a piercing set $P$ of $\cF$ with
\[ |P|\le\frac{3\Lambda_D}{\beta}\cdot\frac q{q-1}\,\tau^*(\cF)+\lfloor\log_q\tau^*(\cF)\rfloor+1 . \]
It uses $O(\log n)$ LP solves and $O(n^7\log n)$ further arithmetic operations.
\end{theorem}
\begin{proof}
The size bound follows from \cref{lem:round-det} exactly as in \cref{thm:rand}, with $m=\lceil3r\Lambda_D/\beta\rceil$ points per round. Each round runs $m=O(r)=O(n)$ steps; each step evaluates $\Phi$ for at most $|U|\le n$ candidates at cost $O(n^5)$ by \cref{lem:dp}. There are $O(\log n)$ rounds. All weights are rationals: the exponents are at most $m$, and $\mu$ is a basic LP solution, so the bit lengths are polynomial.
\end{proof}

\begin{proof}[Proof of \cref{thm:main-det}]
Take $\theta=4$, $\beta=4/49$ (so $\gamma=1/540$) and $q=32$. Then $\Lambda_D=\ln\bigl((216/\ln5)^2\cdot540\cdot A^2\cdot1024\bigr)$ and
\[ \frac{3\Lambda_D}{\beta}\cdot\frac{q}{q-1}=\frac{147}{4}\cdot\frac{32}{31}\cdot\ln\Bigl(\frac{216^2\cdot540\cdot1024}{\ln^25}\,A^2\Bigr)\le2178.3 \]
for $A=29{,}491{,}200$. As before, $\tau^*\le\OPT$ and $\lfloor\log_qx\rfloor+1\le x$.
\end{proof}

\begin{remark}[why fragments]
Without \cref{lem:fragment}, one would take one witness box inside each whole missed rectangle. The lower bound in \cref{lem:end} then needs a large guillotine-separable subfamily of the missed rectangles themselves. Gajjala, Raman and Ray~\cite{GRR} show that the largest such subfamily of a packing of $s$ rectangles can have only $\Theta(s/\log^*s)$ members. That route therefore yields only $O(\log\log^*\OPT)$. Witnesses need only a constant fraction of a rectangle's LP mass, so cuts through rectangles are harmless. A linear-size BSP cuts most rectangles into at most three pieces.
\end{remark}

\begin{remark}[near-linear running time]\label{rem:fast}
Bhore and Chan~\cite{BC25} reduce piercing to small instances that any polynomial-time algorithm can solve as a black box. In the plane the reduction has two steps. The first is input rounding~\cite[Lemma~2.1]{BC25}. Suppose every rectangle is stabbed by one of $O(b)$ given vertical lines and one of $O(b)$ given horizontal lines. Rectangles meeting the same set of grid cells form a class, and keeping one representative per class leaves $O(b^4)$ rectangles. The black box pierces the representatives, and each returned point is replaced by the $4$ corners of its grid cell, which loses a factor $4$. The second step is divide and conquer~\cite[Theorem~2.2]{BC25}: a $b$-ary tree with $b=n^{\delta}$ in each axis reduces a general input to the stabbed case and multiplies the ratio by $O((\log_b n)^2)=O(1/\delta^2)$.

Bhore and Chan note that any polynomial-time approximation for piercing can serve as the black box~\cite[Remark~2.4]{BC25}, and they ask for a constant-factor one~\cite[Section~7]{BC25}. Using \cref{alg:det} as the black box gives, for every fixed $\delta>0$, a deterministic $O(2180/\delta^{2})$-approximation in $O(n^{1+O(\delta)})$ time. Using \cref{alg:rand} gives the same bound with $657$ in place of $2180$, in expected $O(n^{1+O(\delta)})$ time. 
\end{remark}

\paragraph{AI Disclosure.} Claude Opus 5.5 was used to develop the algorithms, proofs and prepare the manuscript. The authors have reviewed the manuscript and take full responsibility for its content and correctness.




\end{document}